# Texture Control for Uniform Ferroelectric Switching at the Nanoscale

Zoe Jacobs[1], Áshildur Friðriksdóttir[1], JeongWoo Jeon[1], Cristian E. Ruano Arens[1], Jimin Kang[1], H.-S. Philip Wong[1], John D. Baniecki[2], Colin Ophus[1], and Paul C. McIntyre[1,2]

[1]Stanford University, United States; [2]SLAC National Accelerator Laboratory, United States

**Abstract**

The programmable polarization of ferroelectric thin films has been widely investigated to enable nonvolatile, low-power memory in integrated circuits[1]. However, shrinking ferroelectric memory devices to the nanoscale dimensions required for leading edge applications produces unacceptable device-to-device variability[2–4]. A major contributor is the anisotropy of the ferroelectric polarization itself and the use of polycrystalline thin films with uncontrolled crystallographic texture in silicon-compatible integration. Here, we produce a strongly preferred crystalline orientation, with polarization axis orthogonal to the film plane, in $Hf_{0.5}Zr_{0.5}O_2$ (HZO) ferroelectric thin films by electric-field assisted crystallization at modest fields and temperatures. The resulting texture produces a greatly enhanced remanent polarization compared to conventionally processed HZO films and a much narrower coercive field distribution. Scanning transmission electron microscopy resolves the atomic-scale phase and lattice orientation of individual grains in a local region, while synchrotron X-ray diffraction provides statistics over a macroscopic film area. Both methods independently verify the control of crystallographic texture of the HZO thin film that underlies the improvements in ferroelectric behavior. Significantly, this crystallographic control enables abrupt polarization switching across a wide range of device sizes, including nanoscale ferroelectric field effect transistors. This work establishes a pathway to uniform and reliable ferroelectric switching in nanoscale devices for advanced integrated circuits.

# Main

Functional materials often exhibit crystalline anisotropy, where their key electrical, optical, magnetic, or mechanical properties depend strongly on crystallographic orientation. Although epitaxy enables precise orientation control of single-crystal thin films[5], many technologically important materials are deposited as polycrystalline thin films due to the structural and chemical nature of useful substrates and the incompatibility of epitaxial growth methods with scalable manufacturing. In these systems, randomly-oriented grain assemblies average anisotropic physical properties over the area of deposited thin films and introduce spatially nonuniform behavior at the nanoscale, limiting device performance and reproducibility[6].

Ferroelectric materials provide a striking example of this challenge, as their spontaneous polarization is intrinsically linked to crystallographic symmetry, making the ferroelectric response highly sensitive to grain orientation in polycrystalline films[7,8]. This limitation is relevant for hafnium oxide-based ferroelectrics, a particularly promising class of materials that combine ferroelectricity and compatibility with conventional semiconductor processing[9]. These oxides, such as hafnium-zirconium oxide (HZO), have emerged as leading candidate materials for integrated ferroelectric memories due in part to their robust ferroelectricity that scales vertically to <10 nm film thickness[10,11]. Ferroelectricity in HZO arises in the non-centrosymmetric orthorhombic $Pca2_1$ phase that has a spontaneous polarization oriented along the crystal’s [001] direction (c-axis)[12]. Consequently, the measured out-of-plane polarization of HZO films depends on the projection of this polar axis onto the film normal direction, such that variations in grain orientation translate directly into variations in the measured ferroelectric response. This provides a fundamental source of device-to-device variability in small-area devices containing only a few grains (Fig. 1a). HZO is typically deposited in an amorphous state by atomic layer deposition (ALD) and subsequently crystallized during thermal annealing, such as a rapid thermal anneal (RTA). In the absence of an epitaxial relationship with the underlying substrate, crystallization during annealing produces a polycrystalline HZO thin film containing nanoscale grains, with varying crystallographic orientation (Fig. 1b). This spatially heterogeneous nano-structure results in nonuniform ferroelectric behavior across the film in the polar response[13], particularly in devices with lateral dimensions comparable to the grain size[14].

Here, we use electric-field assisted crystallization (EFC) as an alternative to conventional thermal annealing. Field annealing methods have been employed previously to tune functional properties of other memory materials systems, including magnetic tunnel junctions and Josephson junctions[15,16]. For ferroelectric HZO, recent studies have added an electric field during conventional high-temperature thermal crystallization[17–20]. However, in these approaches, the field acts as a supplement to thermal annealing, and the temperature during annealing remains high enough to crystallize the film on its own. In EFC, by contrast, an external field applied to the as-deposited, largely amorphous HZO during device fabrication drives crystallization into the ferroelectric phase at low (< 200°C), process-compatible temperatures. Unlike thermal annealing, which typically produces relatively random grain orientations, EFC permits control of the crystallographic texture of the resulting films. Specifically, EFC preferentially promotes polar axis alignment parallel to the applied electric field, resulting in a polycrystalline structure that exhibits a preferred grain orientation ([001] fiber texture) and a higher phase fraction of the desired ferroelectric $Pca2_1$ phase compared with RTA-processed HZO (Fig. 1b). Electrical characterization of metal-ferroelectric-metal (MFM) capacitors shows greatly enhanced remanent polarization and abrupt switching, indicating much improved uniformity of the local coercive field for the EFC-processed films (Fig. 1c). Complementary electron and x-ray diffraction experiments support the resulting c-axis [001] fiber texture, linking crystallographic orientation to the uniform ferroelectric switching in HZO.

Unlike reported devices fabricated through conventional thermal processing methods[21,22], ferroelectric field-effect transistors exhibit remarkable lateral scaling of abrupt polarization switching to dimensions less than 100 nm. Thin film ferroelectric devices with abrupt switching behavior can encode data in highly scaled semiconductor memories that exhibit nonvolatile operation at low write and standby power[23]. Importantly, the crystallographic texture control promoted by EFC can further benefit energy efficiency of microelectronics, as it is achieved at low temperatures suitable for back-end-of-line integration schemes that support compute-in-memory architectures[24,25].

## Electric-Field-Assisted Crystallization

The plasma-enhanced ALD process for HZO can be tuned via the deposition temperature to produce a primarily amorphous film containing a sparse population of nanocrystallites[26]. Metal-ferroelectric-metal (MFM) capacitors are fabricated with HZO and TiN electrodes, and an electric field is applied using bipolar square voltage pulses across the top and bottom electrodes while holding the device at a temperature in the range of 80°C to 180°C (Extended Data Fig. 1). Crystallization reaches saturation on timescales of hundreds of seconds, depending on temperature and frequency, as monitored by the relative change in remanent polarization (Fig. 1d and Extended Data Fig. 1). Notably, the applied field required for crystallization is comparable to the field required to achieve full switching of an otherwise-identical conventional RTA-processed HZO capacitor.

In contrast to conventional RTA crystallization (performed in these experiments at 500°C for 30 seconds), EFC produces a higher remanent polarization (32.2 vs. 19.7 $\mu C/cm^2$) and a steeper switching slope around the average coercive field in the polarization-voltage hysteresis loop (Fig. 1c). Capacitors in Fig. 1c are compared after $10^6$ cycles of polarization switching, as this is required to ensure complete polarization “wake-up” of the RTA-processed device[27]. The switching field distribution during a trapezoidal voltage sweep is quantified by fitting the switching current peak and extracting its peak position and full width at half maximum (FWHM) (Extended Data Fig. 2a-c). EFC produces a much narrower switching current peak (0.45 MV/cm vs. 0.75 MV/cm), consistent with significantly less structural heterogeneity compared to the RTA fabricated HZO devices. This ferroelectric response has also been achieved in thinner HZO films (5 nm), which permit reduced programming voltage and power consumption in memory operation (Extended Data Fig. 2d-e). Additionally, EFC capacitors exhibit little wake-up or fatigue during this additional endurance cycling, demonstrating robust and stable switching during extended post-crystallization polarization switching (Fig. 1e). The RTA processed films show more pronounced wake-up behavior, which is commonly attributed to the field-induced transformation of non-ferroelectric HZO into the ferroelectric $Pca2_1$ phase during field cycling[27,28]. This effect is significantly reduced in the EFC capacitors.

## Structural Characterization of Crystallographic Texture

To determine how the crystallization process influences HZO film structure, we analyzed capacitors using cross-sectional transmission electron microscopy (TEM), providing atomic-scale spatial resolution images of the local grain morphology. TEM images confirm the expected HZO thickness and polycrystalline nature of the films evidenced by the diffraction contrast among individual grains (Fig. 2a and Extended Data Fig. 3).

Four-dimensional scanning TEM (4D-STEM) was used to quantitatively characterize the crystal phase and orientation. In 4D-STEM, an electron beam is rastered across the sample while a two-dimensional electron diffraction pattern is collected at each probe position[29]. These diffraction patterns are indexed against reference structures to generate spatially resolved phase and orientation maps[30] (Fig. 2b). The EFC film exhibits a slightly larger fraction of the ferroelectric orthorhombic ($Pca2_1$) phase compared with the RTA film (Fig. 2c, d). We hypothesize that the applied electric field preferentially favors formation of the polar orthorhombic phase during crystallization through its coupling to the spontaneous polarization, thereby favoring the ferroelectric phase over competing non-ferroelectric phases. However, the small increase in orthorhombic phase fraction cannot by itself account for the large change in ferroelectric response.

Because the orientation of the polar axis determines the local out-of-plane polarization, we quantify the orientation of individual HZO grains by calculating the dot product between the film-normal unit vector ($\hat{G}$) and the $Pca2_1$ crystallographic c-axis unit vector, which corresponds to the polarization direction ($\hat{P}$)[31]. A value of unity for this product represents an HZO grain with its polar axis parallel to the film normal and therefore the maximum possible out-of-plane polarization (Fig. 1a). The resulting orientation distributions, compiled from multiple cross sections, reveal a pronounced preference for grains oriented toward the film normal in the EFC samples compared with the more randomly oriented grains in the RTA samples (Fig. 2e, f). This preferred orientation provides a structural explanation for the enhanced out-of-plane polarization and more abrupt switching characteristics (Fig. 1) observed in the films crystallized under an applied electric field.

Grazing incidence X-ray diffraction (GIXRD) complements the 4D-STEM measurements by providing a structural probe averaged over a much larger sample area. Synchrotron X-rays were used at a shallow incidence angle to maximize the interaction volume with the thin film, resulting in a beam footprint approximately 200 µm wide and 10 mm long across an array of fabricated MFM capacitors crystallized by either RTA or EFC methods prior to the diffraction measurement (Fig. 3a). The one-dimensional integrated diffraction patterns show nearly identical peak positions for both samples (Fig. 3b). However, the ferroelectric orthorhombic ($Pca2_1$) reflections overlap significantly with those of the tetragonal and other competing phases in HZO, so small differences in phase fraction, such as the small increase in orthorhombic content in the EFC film observed by 4D-STEM, are not readily resolved by GIXRD for these samples. We, therefore, use GIXRD to assess crystallographic texture rather than phase fraction. To quantify the texture, the resulting Debye-Scherrer rings were analyzed as a function of azimuthal angle (Fig. 3d-e). Uniform intensity around a diffraction ring indicates randomly oriented grains, while azimuthal intensity variations indicate a preferred orientation. We analyzed the azimuthal ($\chi$) intensity of the strongest low-index orthorhombic reflections, (111) and the {200} family, where $\chi = 90°$ corresponds to the film normal. These reflections have nearly uniform intensity for the RTA film, indicating weak texture (Fig. 3f), and strong azimuthal variations for the EFC film (Fig 3g.). For the [001] fiber texture, the (111) plane normals lie approximately 55° from the fiber axis (Fig. 3c), giving two (111) maxima on either side of the film normal. The (200) intensity peaks are found near $\chi = 0°$ and 180°, placing the a-axis in the film plane. Because the $b$ and $c$ lattice parameters are nearly equal, the (020) and (002) reflections overlap in q. Their combined ring has maxima near $\chi = 0°$ and 180° and near $\chi = 90°$, consistent with in plane (020) and out-of-plane (002) plane normals for [001] fiber texture. Together, these GIXRD data in Fig. 3 are consistent with a significant [001]-oriented fiber texture in the EFC film across the large MFM capacitor area analyzed. Additionally, because the measurements were performed on MFM capacitor stacks, the diffraction patterns also contain reflections from the crystalline TiN electrodes, which exhibit their own crystallographic texture, as is evidenced by their azimuthally varying intensity. However, the TiN texture is essentially identical for the RTA and EFC samples and, therefore, does not account for the differences observed in the HZO diffraction patterns.

## Scaled Device Performance

Figure 4 shows ferroelectric thin film transistors (FeFETs) fabricated with different HZO crystallization methods and channel widths ranging from 2 µm down to 100 nm. Such scaling typically exposes strong device-to-device variation in the polarization switching characteristics of conventionally processed HZO[2,3]. Indium oxide doped with 2 at% tungsten (IWO) was selected as the channel material for its compatibility with low temperature processing and its favorable interface with HZO[32,33]. The Ni electrodes for source and drain define the channel length, and the channel width was defined by a lithography step (Fig. 4a, b). In conventionally fabricated HZO transistors, reducing the channel area increases device-to-device variability in the turn-on and turn-off behavior of FeFETs, as fewer HZO domains overlap the channel and their individual local switching fields contribute to a pronounced, stochastic behavior of the device[2,3,34] (Fig. 4c). This variability presents a severe barrier to the use of polycrystalline ferroelectric devices in highly scaled on-chip memories[35–37].

Representative $I_{DS}$-$V_{GS}$ curves show the transfer characteristics of the devices (Fig. 4d, e). To probe the switching behavior directly, we applied a pulse sequence designed to resolve the contributions of heterogeneous polar domains (Fig. 4f). The sequence consists of gate set pulses of increasing amplitude, each followed by a read pulse at constant $V_{GS}$ = 0.5 V and $V_{DS}$ = 0.1 V, which allows one to monitor the channel conductance as a function of the ferroelectric state as the HZO polar domains switch between erased and programed states. In a thermally crystallized FeFET, a wide channel containing hundreds of HZO grains shows a gradual, stretched-out transition between states as domains switch over a broad distribution of applied fields (Fig. 4g). A narrow channel containing only a few relatively randomly oriented grains exhibits stochastic switching, seen as discrete, intermediate conductance states[22] (Fig. 4h) and as device-to-device and cycle-to-cycle variability. In contrast, FeFETs made with highly textured EFC HZO show an abrupt increase in source-to-drain current at a well-defined applied field (Fig. 4i, j and Extended Data Fig. 4). Wide (2 μm) EFC devices exhibit a discrete transition from $I_{DS,erase}$ to $I_{DS,program}$, consistent with polar domains switching within a narrow range of applied fields. Remarkably, this abrupt switching behavior is largely reproduced at 100 nm channel width (Fig. 4j), with a strong suppression of the intermediate conductance states relative to RTA devices. The slightly higher coercive voltage during the initial sweep compared with subsequent sweeps can be attributed to initial-cycle conditioning, such as redistribution of defects and trapped charge, after which the switching is reproducible. The preservation of abrupt, two-state switching without a drawn-out progression through intermediate conductance states in both wide and narrow channels is particularly significant for scaling, demonstrating that crystallographic texture control suppresses stochastic switching and reduces variability as device dimensions approach the size of individual grains. Together, these results show that crystallographic texture control in polycrystalline ferroelectric films can produce uniform polarization switching even at nanoscale dimensions.

## Conclusion

We have demonstrated that controlling crystallographic texture in polycrystalline ferroelectric thin films enables abrupt and spatially scalable ferroelectric switching, thus offering a route to area-independent ferroelectric memory operation down to previously unachievable dimensional scales. HZO films crystallized under an applied electric field and at low temperatures compatible with back-end-of-line integration in silicon circuits exhibit a strongly preferred grain orientation, with the polarization axis of the $Pca2_1$ ferroelectric phase preferentially aligned in the out-of-plane direction. This texture enhances ferroelectric response, resulting in high remanent polarization and a narrow distribution of local coercive fields in MFM devices. Importantly, this greatly enhanced switching uniformity is maintained as device dimensions approach small multiples of the HZO grain size, where variations in individual crystallite orientation would otherwise lead to stochastic switching events and highly variable device operation. More broadly, this work points to the potential for crystallographic texture engineering via electric fields applied during thin film device fabrication to harness the anisotropy of key physical properties in polycrystalline material systems.

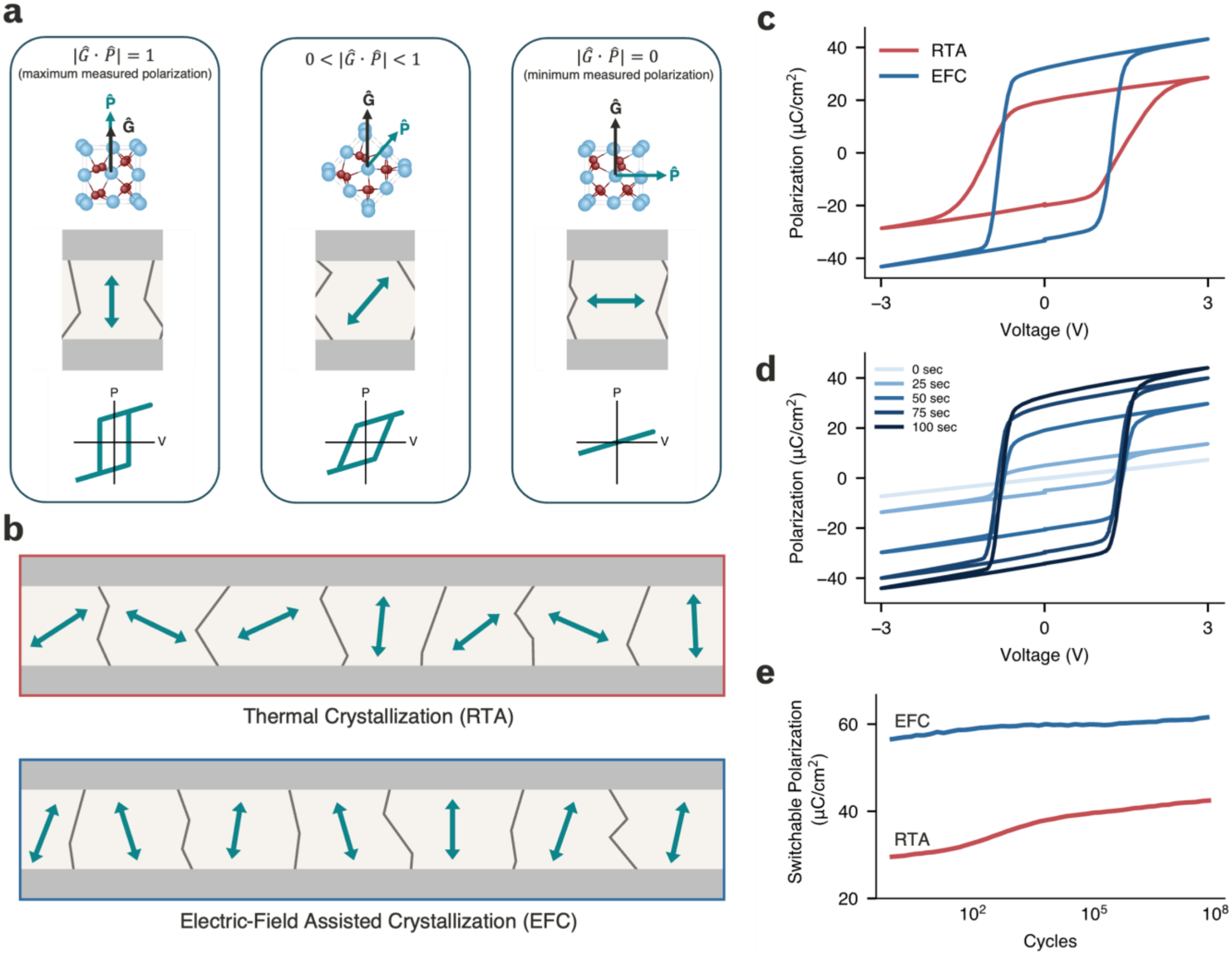

**Fig 1. Crystallographic texture improves the ferroelectric response of HZO films.** a, Relationship between the crystallographic polarization direction and the out-of-plane film normal, illustrating the local resulting local polarization response. b, Schematic of crystalline HZO thin films after rapid thermal annealing (RTA, top) and electric-field assisted crystallization (EFC, bottom), producing randomly and preferentially oriented crystal grains, respectively. c, PV hysteresis loops for RTA and EFC capacitors. RTA conditions: 500°C for 30 seconds; EFC conditions: 140°C for 100 seconds under 100 Hz 2.6 V bipolar pulses. Both capacitors were subject to an additional $10^6$ cycles of polarization switching at 1 MHz to ensure complete wake-up. d, PV hysteresis loops showing evolution of ferroelectricity during the EFC process as the HZO transforms from an amorphous dielectric to a crystalline ferroelectric. e, Polarization switching characteristics under bipolar pulses of ±3 V at 500 kHz, showing pronounced wake-up of RTA HZO and much more stable polarization of EFC HZO.

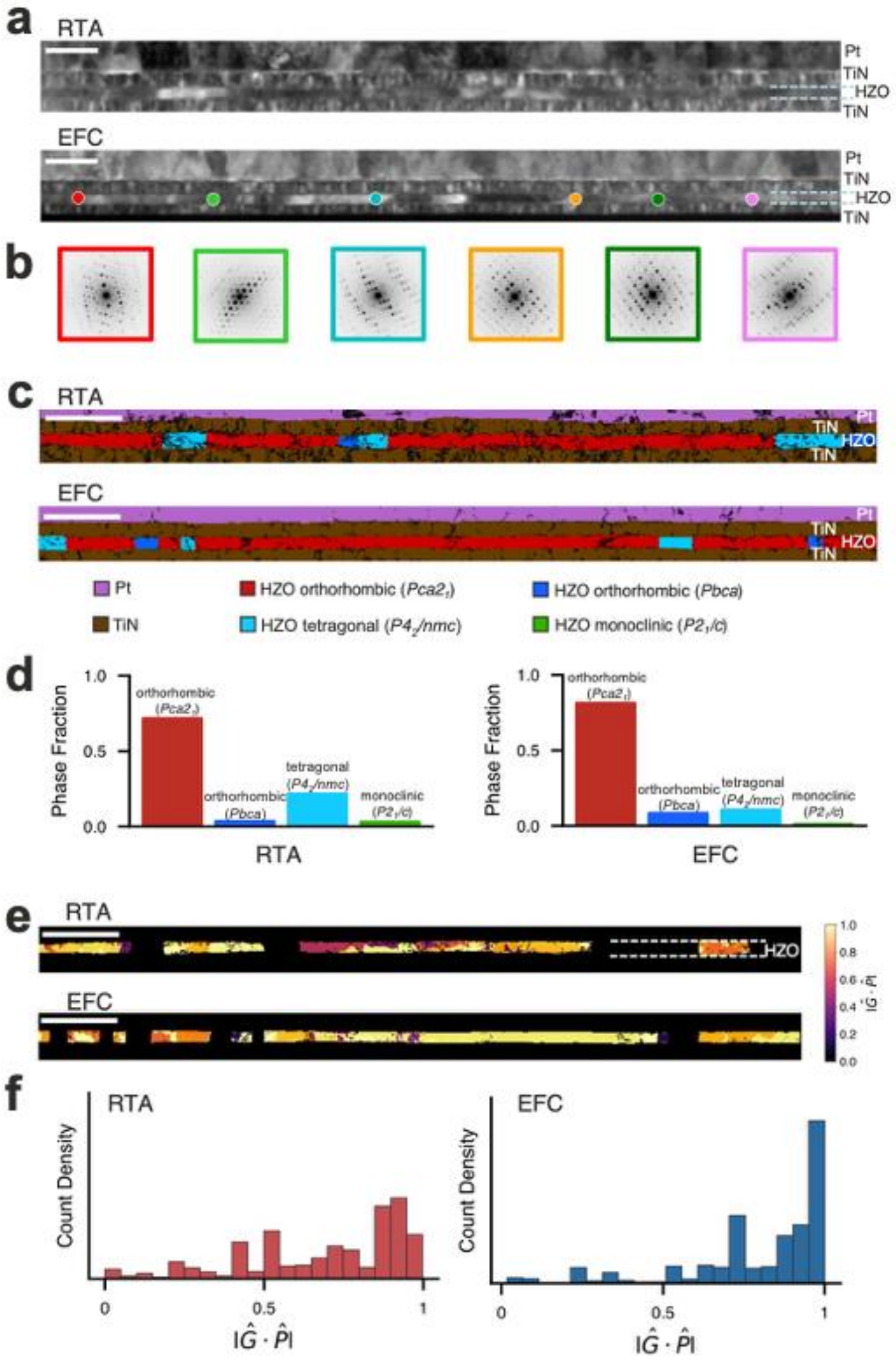

**Fig 2. Local phase and orientation analysis of HZO films.** Scale bar, 50 nm for all images. a, Cross-sectional TEM images of EFC and RTA HZO capacitors, immediately after their respective crystallization processes, with no additional cycling. b, Representative electron diffraction patterns collected by rastering the electron beam across the cross section. c, Cross-sectional STEM phase maps from RTA and EFC HZO films, with crystallographic phase identified from the diffraction patterns in (a). d, Distribution of phase fractions, compiled from multiple cross-sectional regions. e, Grain orientation maps, colored by the dot product between each grain’s polarization direction and the film normal. f, Corresponding distributions of the polarization-film-normal dot product, showing enhanced preferential orientation in the EFC HZO.

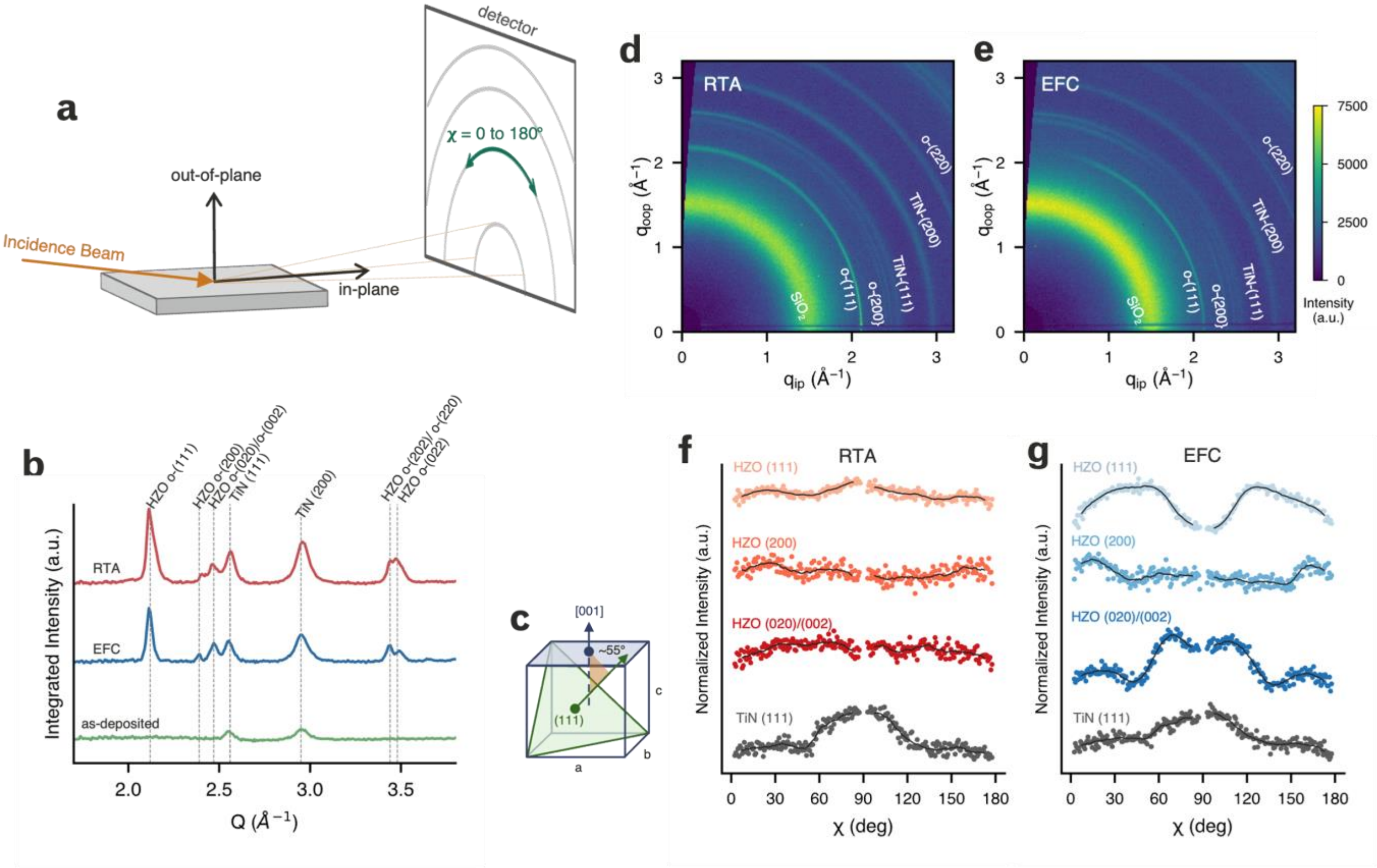

**Fig 3. Crystallographic texture in HZO films analyzed by synchrotron GIXRD**. a, Schematic of the grazing-incidence X-ray diffraction geometry used for synchrotron measurements, collected at 59 keV. b, Background-subtracted one-dimensional GIXRD patterns obtained by integrating the two-dimensional diffraction data from MFM capacitor arrays. The as-deposited capacitor stack exhibits only TiN reflections, whereas the RTA and EFC samples show similar HZO diffraction peak positions, consistent with the $Pca2_1$ phase. c, Schematic illustrating the orientation of the HZO (111) plane with respect to the expected [001] fiber-texture axis. d-e, Reciprocal space maps of the Debye-Scherrer rings from RTA and EFC HZO. f-g, Azimuthal ($\chi$) intensity distributions with a moving average line for selected low-index HZO reflections.

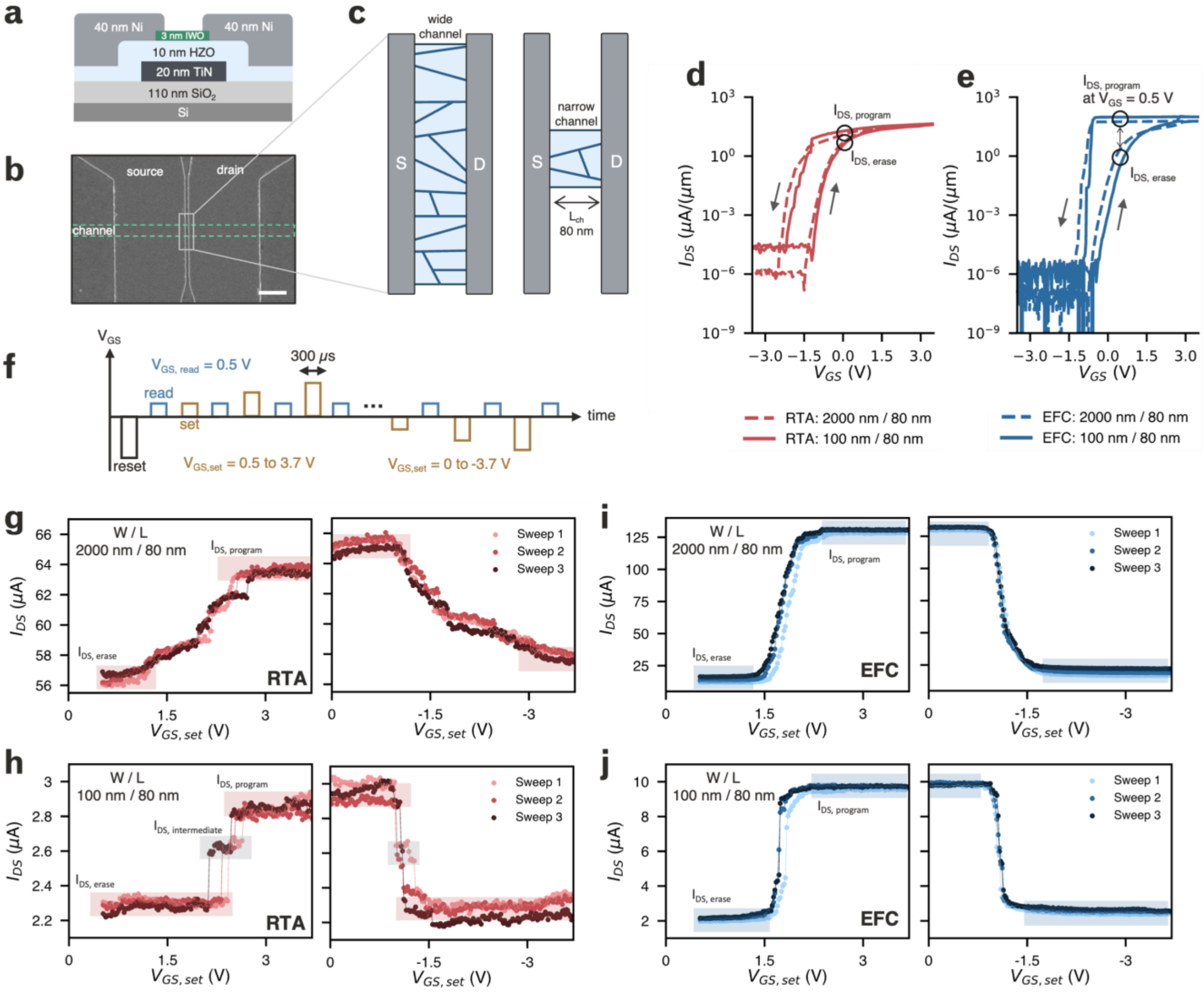

**Fig 4. Abrupt polarization switching in EFC FeFETs across channel widths.** a, Schematic of the FeFET device. b, SEM image of representative FeFET. Scale bar, 500 nm. c, Schematic of the channel area with HZO grains for a wide and a narrow channel. d-e, $I_{DS}$-$V_{GS}$ characteristics of short-channel RTA (d) and EFC (e) FeFETs for different channel widths. f, Pulse scheme used to characterize ferroelectric domain switching effects on channel conductance[22]. g-h, For RTA FeFETs, $I_{DS}$ during read pulse ($V_{GS}$ = 0.5 V) following each set pulse for RTA FeFETs with wide (g) and narrow (h) channels, showing channel conductance modulated by ferroelectric switching. i-j, The same measurement for EFC FeFETs with wide (i) and narrow (j) channels.

# Methods

## MFM capacitor fabrication

MFM capacitors were fabricated on Si substrates. A 10-nm-thick TiN bottom electrode was deposited by RF-reactive sputtering from a Ti target in a sputtering system at a power of 200 W, using $N_2$ as the reactive gas. A 10-nm-thick HZO film was subsequently deposited by plasma-enhanced atomic layer deposition (PEALD) at 250°C, using tetrakis(dimethylamino)hafnium (TDMAH) and tetrakis(dimethylamino)zirconium (TDMAZ) as the Hf and Zr precursors, respectively, with oxygen plasma as the oxygen source. Thickness was confirmed by ellipsometry and composition by X-ray photoelectron spectroscopy (Supplementary Fig. 1). A 10-nm-thick TiN top electrode was then deposited by RF-reactive sputtering. Next, Pt contact pads (40 nm) were patterned by photolithography and lift-off, defining 30 µm square capacitors. The exposed top TiN electrode was selectively removed using a standard clean 1 (SC1) solution consisting of $NH_4OH$:$H_2O_2$:$H_2O$ in a 1:1:5 volume at 50°C for 2 minutes. The HZO films were crystallized either by RTA (500°C for 30 seconds in nitrogen) or by EFC, as described below.

## Electric-field assisted crystallization

EFC was performed in a Cascade probe station with the chuck heated to 140°C and a nitrogen purge. A bipolar square wave voltage waveform was applied across the MFM capacitors for about 100 seconds at a frequency of 100 Hz, with 1 µs rise and fall times. The applied voltage corresponded to an electric field amplitude of 2.6 MV/cm across the 10-nm-thick HZO layer. The waveform was generated using a Keithley 4200A-SCS Parameter Analyzer.

## FeFET fabrication

The FeFET gate stack was fabricated on a Si substrate with a thermally-grown 100-nm-thick oxide. The bottom gate is 20-nm-thick TiN deposited by the same RF-reactive sputtering as described above, and the TiN gate was patterned by reactive ion etching with a $Cl_2$/$BCl_3$ chemistry. 10 nm of HZO was deposited by PEALD at the same conditions discussed previously. A 40-nm-thick TiN sacrificial top electrode was deposited and patterned by lift-off to define capacitor structures, and the HZO was crystallized with the EFC conditions described above. Following crystallization, the sacrificial TiN electrode was removed using a 3-minute SC1 etch. The amorphous oxide semiconductor channel was deposited by PEALD at 225°C, using cyclopentadienyl-indium (CpIn) and bis(t-butylimido)-bis(dimethylamido)-tungsten ($(BuN)_2(Me_2N)_2W$) precursors to achieve $In_2O_3$ with 2% $WO_3$ doping. The channel was patterned by electron-beam lithography and etched using reactive ion etching with a $Cl_2$/$BCl_3$ chemistry. The source and drain were 40 nm of Ni and were patterned with electron-beam lithography and deposited via electron-beam evaporation and lift-off.

## Electrical characterization

Electrical measurements were performed using a Keithley 4200A-SCS Parameter Analyzer and a Keysight 4156C at a Cascade probe station. Measurements were performed in the dark under continuous nitrogen purge. Pulsed current-voltage measurements were acquired using 10 µs rise and fall times. Ferroelectric polarization-voltage, endurance, transfer characteristics, and pulsed measurements were performed using the measurement protocols described in the corresponding figure captions.

## Specimen Preparation and Thickness Characterization

Cross-sectional lamellae were prepared using an inverted focused ion beam (FIB) lift-out geometry to minimize lamella bending while obtaining sections with thickness equal to the HZO grain size (~10 nm). Final thinning was performed using argon plasma FIB milling to reduce ion implantation damage. The relative specimen thickness ($t/\lambda$), measured by low-loss EELS, ranged from approximately 0.1 to 0.5, corresponding to estimated specimen thicknesses of approximately 7, 13, 24, and 36 nm for each cross sectional area of the EFC sample.

## 4D-STEM Nanobeam Diffraction Acquisition

Four-dimensional scanning transmission electron microscopy (4D-STEM) data were acquired on a Thermo Fisher Scientific Spectra 300 (S)TEM operated at 300 kV, using nanobeam electron diffraction (NBED) with a convergence semi-angle of 1 mrad. Diffraction patterns were recorded on a DECTRIS ARINA hybrid-pixel detector (192 × 192 pixels) with a dwell time of 500 μs per pattern and a probe current of 40 pA. Each scan comprised 2048 × 128 probe positions with a step size of 0.845 nm. Based on the probe current, dwell time, and area per scan position, the estimated electron dose was approximately $1.7 \times 10^3$ $e^-/Å^2$. The near-parallel probe produced well-separated diffraction disks and had an estimated diameter of 1–2 nm, sufficient to resolve individual HZO grains and distinguish the HZO layer from the adjacent TiN electrodes. To reduce the effects of dynamical scattering and improve phase identification, data collection was performed using multi-angle precession electron diffraction (MAPED) with a precession tilt angle of 17 mrad. MAPED is implemented by sequentially tilting the electron beam about the optic axis while maintaining a fixed probe position on the specimen, acquiring one on-axis diffraction pattern and four off-axis patterns: $+q_x$, $-q_x$, $+q_y$, $-q_y$, at a tilt magnitude of 17 mrad (≈1°)[38,39]. Collecting diffraction patterns at these multiple azimuthal beam-tilt directions symmetrically samples reciprocal space about the optical axis, reducing the influence of systematic diffraction asymmetries and channeling effects that can distort intensities in single-acquisition NBED. The five datasets acquired at each probe position were subsequently combined and cross-correlated to produce averaged diffraction patterns with enhanced signal-to-noise ratio and more representative Bragg peak intensities.

## 4D-STEM Nanobeam Diffraction and Phase Orientation Identification

Phase identification was performed by template matching of the experimental diffraction patterns against a library of simulated kinematical diffraction templates calculated for candidate crystal structures using py4DSTEM[30,40]. A full orientation library was generated with a zone-axis step size of 1° using for the ferroelectric orthorhombic (space group $Pca2_1$), nonpolar orthorhombic (*Pbca*), tetragonal ($P4_2/nmc$), and monoclinic ($P2_1/c$) phases. The normalized cross-correlation coefficient between the experimental diffraction pattern and every template in the library was computed. For the orthorhombic phase, polarization vectors were extracted from confirmed orientations and quantified using the metric $|\hat{G} \cdot \hat{P}|$[31].

## Synchrotron X-ray diffraction

Synchrotron GIXRD experiments were performed at beamline 11-ID-B of the Advanced Photon Source (APS) at Argonne National Lab. Samples consisted of the MFM stack deposited on SiO2 substrates, with arrays of 25 capacitors in a row. Each capacitor measured 100 μm by 150 μm, with 5 μm spacing between adjacent capacitors. X-ray measurements were performed using an incident photon energy of 59 keV and an incidence angle of 0.025°, with the incident beam defined by slits to a size of 400 μm x 2 μm (horizontal x vertical).  Scattering data were collected using a PerkinElmer XRD1621 amorphous-silicon area detector. Diffraction images were integrated using the Python library pyFAI, with data processing and visualization performed using xdart.

**Acknowledgements**

We thank K. Jana, D. Dede, and A. Ruperto of Stanford University for insightful discussions on oxide semiconductors. We thank D. Chaykin and R. Rathod of Stanford University and J. Hoffman of Argonne National Laboratory for their support with synchrotron beamtime, and V. Thampy and U. Ruett from SLAC National Laboratory for their support with beamtime experimental set up and data analysis. We also thank C. Kline, G. Catalano, N. Mehta, and all the staff of the Stanford Nanofabrication Facility for their assistance with sample fabrication, A. Barnum for TEM advice and contributions to MAPED development, and S. Ribet for support with MAPED. Sample fabrication and 4D-STEM measurements were performed at nano@stanford (RRID:SCR_026695). Synchrotron measurements were performed at the Advanced Photon Source (APS), a U.S. Department of Energy (DOE) Office of Science user facility operated by Argonne National Laboratory under Contract No. DE-AC02-06CH11357.

**Funding Sources**

Z.J. acknowledges support from the NSTXL (National Security Technology Accelerator) under Subcontract N00164-23-9-G057-03, CMOS+X: Integrated Ferroelectric Technologies for Ultra Efficient AI Hardware and the US Department of Energy (DOE) Office of Science under FWP-101256, Enabling Science for Transformative Energy-Efficient Microelectronics. Z.J. and J.K acknowledge support from the Stanford Nonvolatile Memory Technology Research Initiative. A.F. and C.E.R.A. acknowledge support from the DOE Office of Science under FWP-100786, Atoms-to-Systems Co-Design: Transforming Data Flow to Accelerate Scientific Discovery. J.J., J.D.B., C.O., and P.C.M. acknowledge support from the DOE Office of Science under FWP-101256, Enabling Science for Transformative Energy-Efficient Microelectronics.

**Author Contributions**

P.C.M. and J.D.B. conceived and directed the project, and P.C.M. supervised the work. Z.J. deposited the thin-film stacks, fabricated the capacitor and transistor devices, and performed the electrical measurements and SEM characterization. Z.J. also prepared the samples for the synchrotron experiments, performed the experiments, and analyzed the data. Á.F. prepared the TEM lamellae, acquired the 4D-STEM data, and analyzed the 4D-STEM data, under the supervision of C.O. J.W. and C.E.R.A. contributed to device fabrication and measurements. J.K. deposited the $In_2O_3$ used in the transistor experiments and helped with transistor measurements under the supervision of H.S.P.W. J.W. also assisted with transistor measurements and collected the XPS data. Z.J. and P.C.M. co-wrote and revised the manuscript with input from all authors. All authors discussed the results and commented on the manuscript.

**Competing Interests**

The authors declare no competing interests.

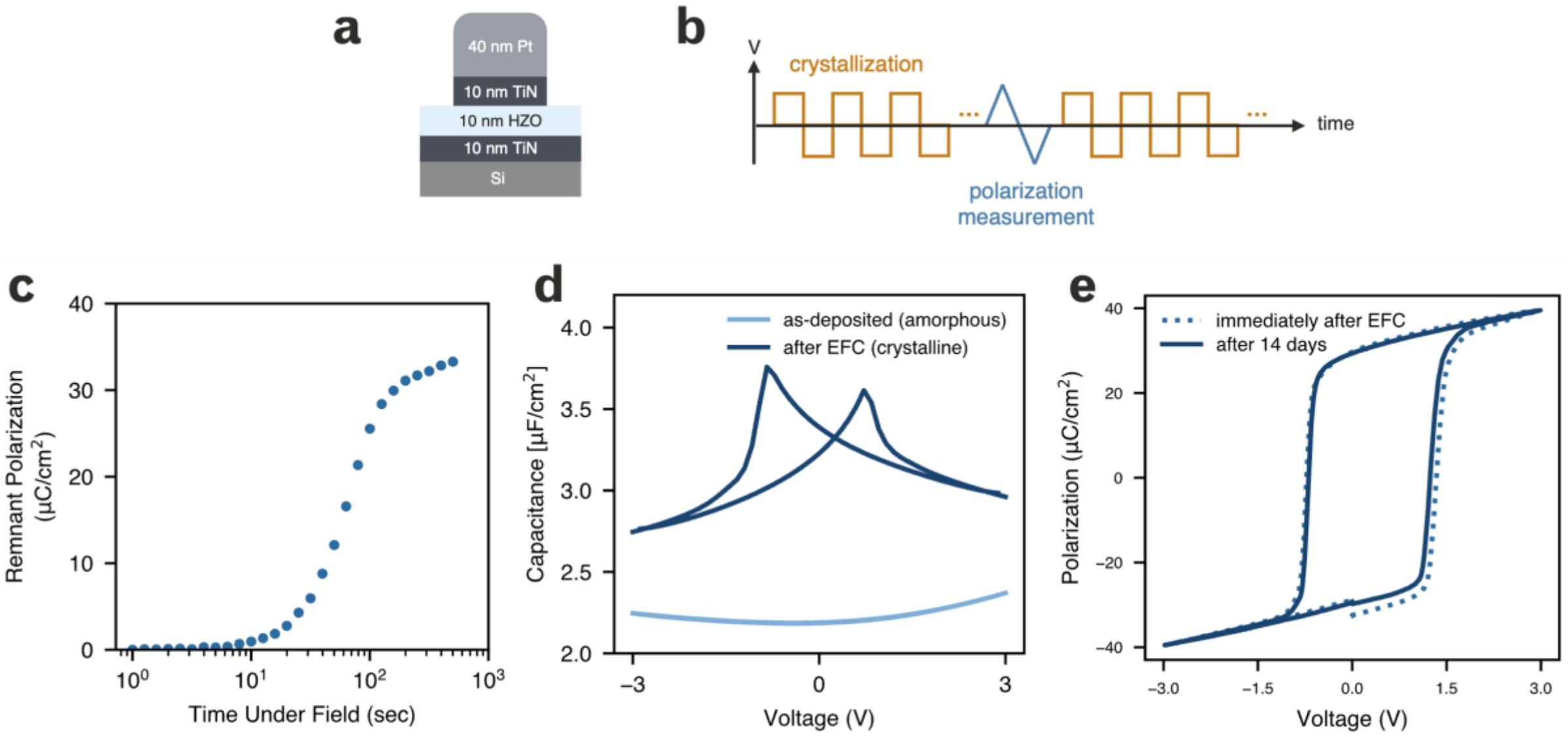

**Extended Data Fig. 1. Electric-field assisted crystallization (EFC) process**. a, Metal-ferroelectric-metal capacitor structure used to apply the bias (square capacitor with 30 μm side length). b, Voltage pulse scheme. Bipolar square pulses have an amplitude of 2.6 V and a frequency of 100 Hz, and the triangular pulse for polarization measurement is swept from +3 to -3 V. c, Remnant polarization, as measured by the triangular pulse, as a function of time under field. The polarization increases as the film transforms from an amorphous dielectric to a crystalline ferroelectric. d, Capacitance-voltage curves of an as-deposited amorphous HZO capacitor and an EFC capacitor, confirming the transformation into a ferroelectric. e, P–V hysteresis loops measured immediately after EFC and after 14 days of storage in a nitrogen box in the dark, showing that the ferroelectric phase is stable.

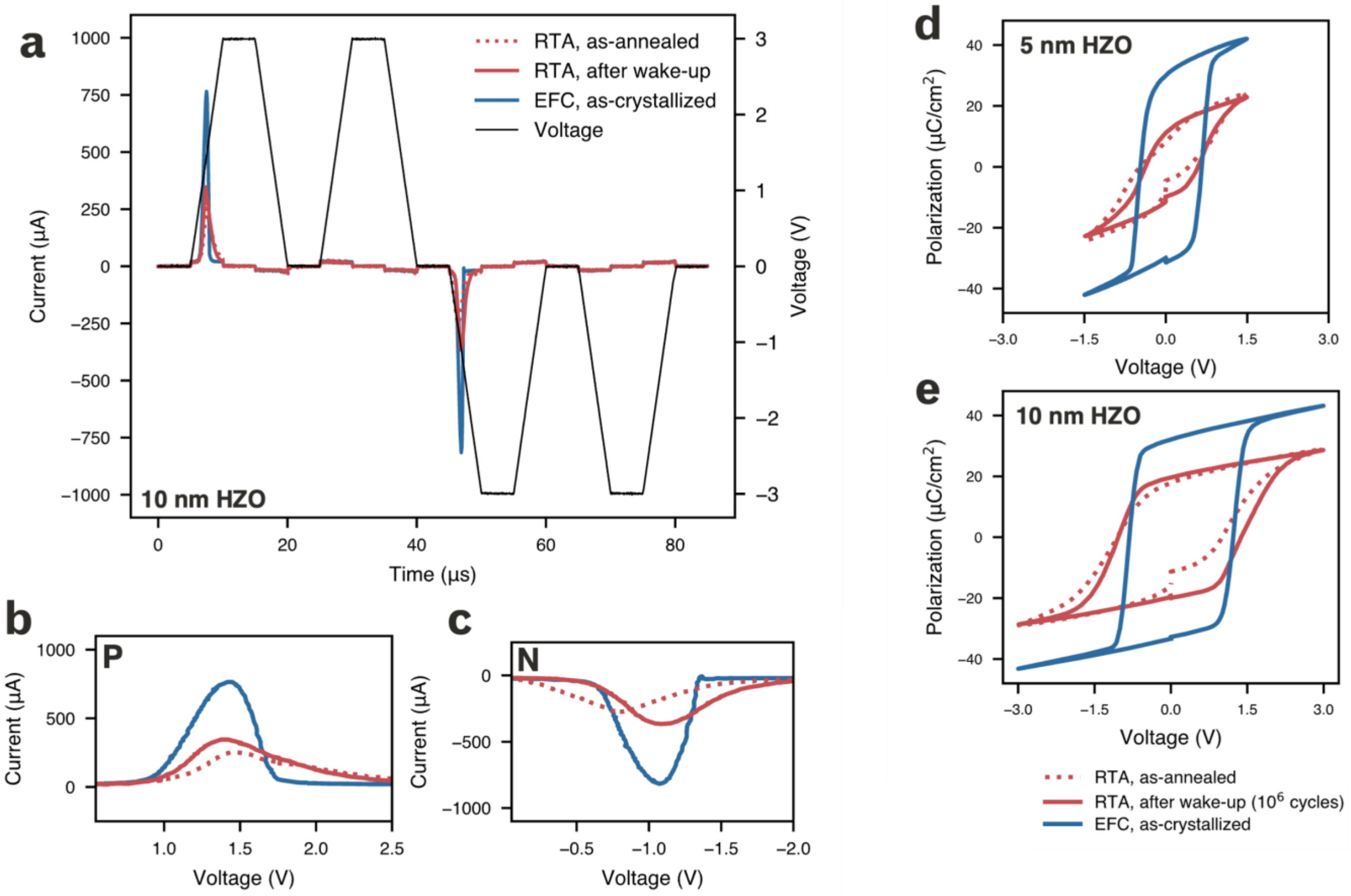

**Extended Data Fig 2. Switching behavior of RTA- and EFC-treated capacitors.** a, Positive-Up-Negative-Down (PUND) measurement of ferroelectric capacitors. b, c, Switching current peaks corresponding to the positive (b) and negative (c) pulses. EFC-treated capacitors show larger switching current response and a narrower switching peak, consistent with improved uniformity of the local coercive field of the polycrystalline HZO. The asymmetry in the RTA current peaks is consistent with a population of domains requiring a larger driving force to switch than the mean, presumably due to unfavorable polarization direction relative to the field applied during the PUND measurement. d,e, Polarization-voltage (P-V) responses of 5 nm and 10 nm thickness HZO capacitors, respectively, comparing EFC and RTA. RTA conditions: 500°C for 30 s. Polarization switching for wake-up at 1 MHz, 3 V. EFC conditions: 140°C for 100 s under 100 Hz bipolar voltage pulses with amplitudes of 1.6 V for 5 nm HZO and 2.6 V for 10 nm HZO.

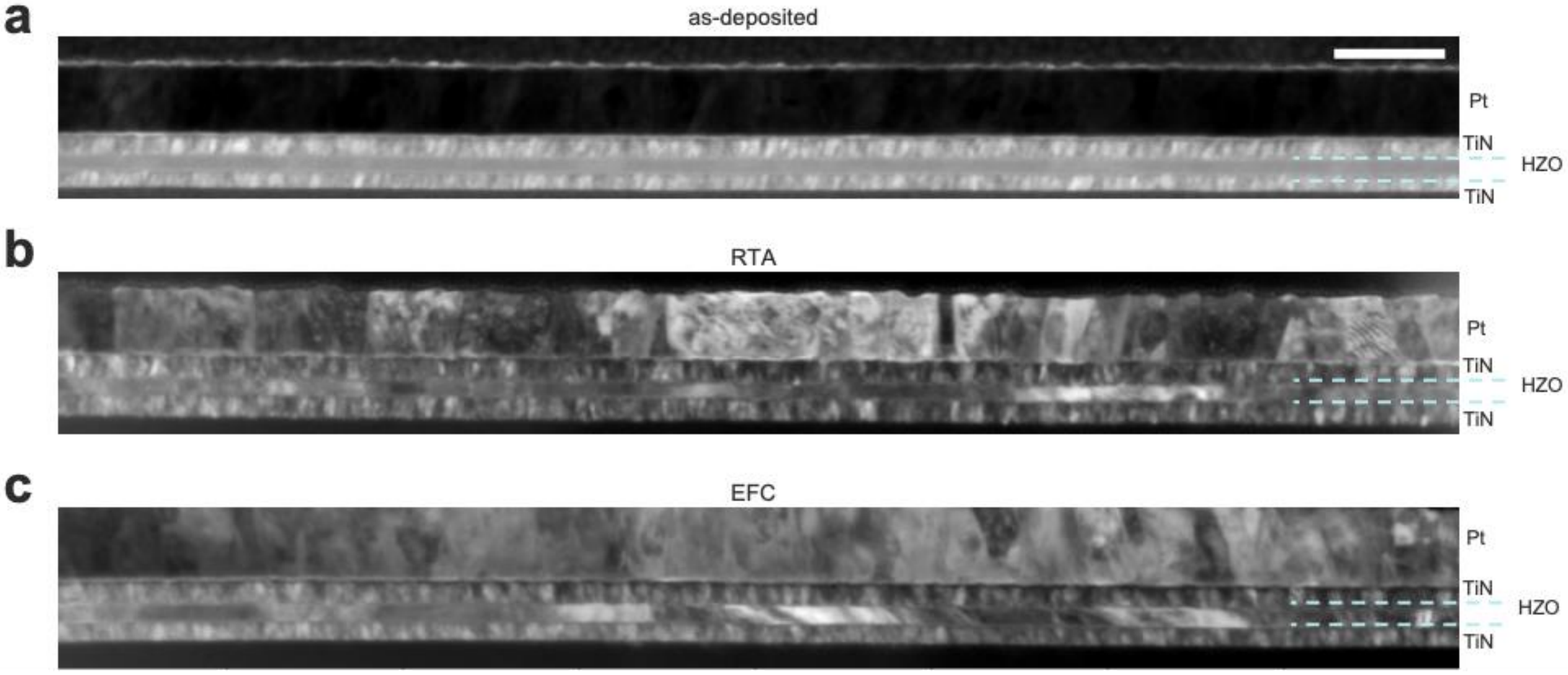

**Extended Data Fig. 3. Cross-sectional TEM images of HZO capacitor stacks before and after crystallization.** a, As-deposited metal–ferroelectric–metal (MFM) stack, showing no discernible grain contrast in the amorphous HZO layer. Scale bar, 50 nm. b,c, MFM stacks after RTA and EFC, respectively. Grain diffraction contrast in the HZO layer is consistent with crystallization of the initially quasi-amorphous film following both treatments.

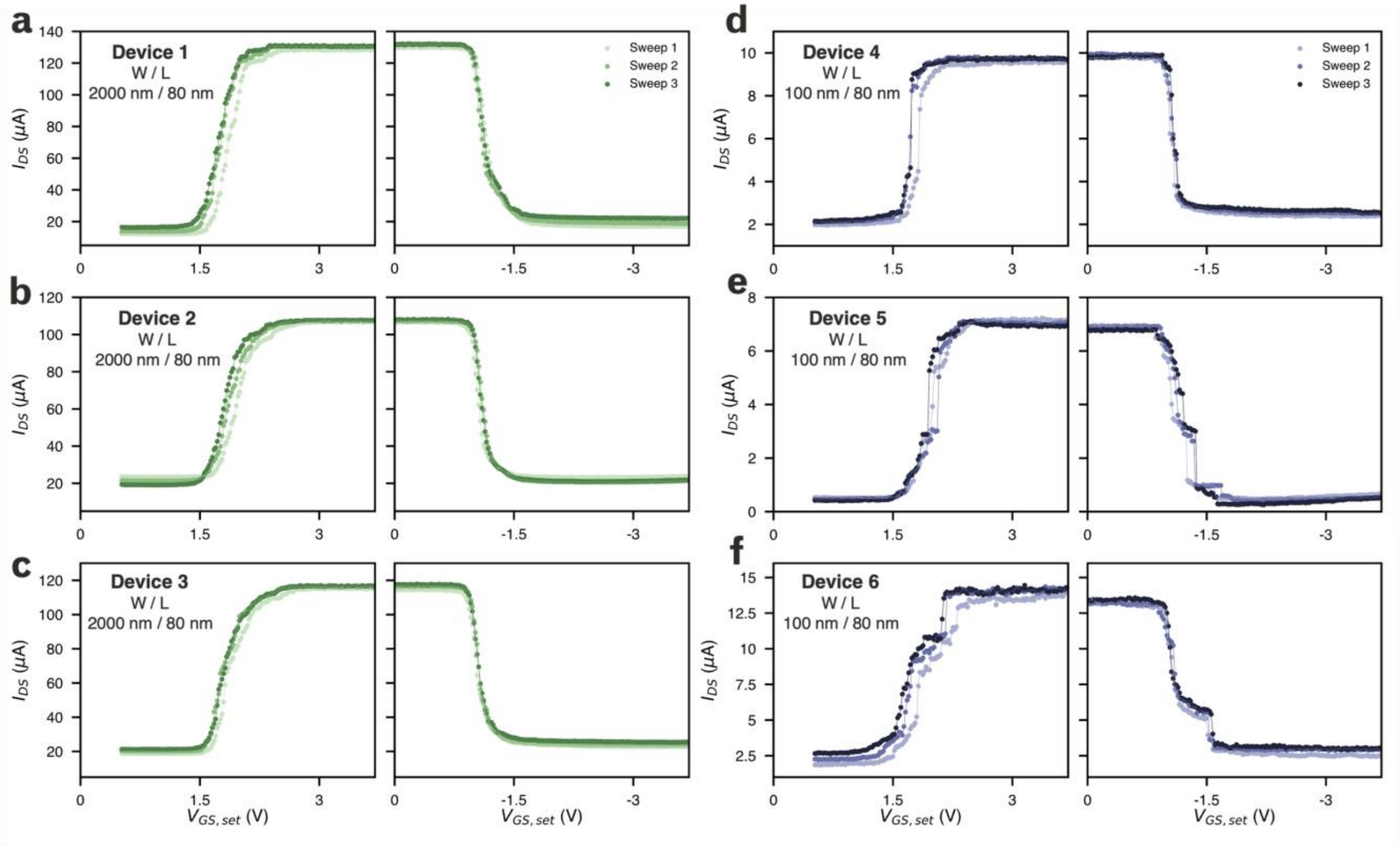

**Extended Data Fig. 4. Pulsed switching of multiple EFC FeFET devices.** a-f, $I_{DS}$ measured at $V_{GS}$ = 0.5 V and $V_{DS}$ = 0.1 V after a $V_{GS}$ set pulse of increasing amplitude, for six short-channel EFC devices: three wide-channel (a-c) and three narrow-channel (d-f). The channel conductance reflects the ferroelectric programmed state. All size devices show an abrupt increase in $I_{DS}$ at a similar set-pulse amplitude. Device-to-device and sweep-to-sweep variation is consistent with unusually uniform polarization switching across the channel, even as the area of the HZO is significantly reduced.

# Supplementary Information

## Supplementary Note 1. Additional Fabrication Details

This note provides additional details of the fabrication processes to allow replication of the devices.

*HZO deposition.* HZO films were deposited by plasma-enhanced atomic layer deposition (PEALD) at 250 °C using tetrakis(dimethylamino)hafnium (TDMAH) and tetrakis(dimethylamino)zirconium (TDMAZ) as the Hf and Zr precursors, respectively. Argon served as both the carrier gas for precursor delivery and the purge gas. Each precursor pulse lasted 0.25 s and was followed by a 20 s oxygen plasma exposure. The growth per cycle (GPC) was approximately 0.97 Å per cycle. Thickness of the films was confirmed by ellipsometry and atomic force microscopy (AFM).

*IWO deposition.* Indium oxide doped with tungsten (IWO) was deposited by ALD using a supercycle approach, in which every 8 cycles of $In_2O_3$ were followed by 1 cycle of $WO_3$ to achieve a nominal tungsten content of 2 at%. Film composition was confirmed by x-ray photoelectron spectroscopy (XPS).

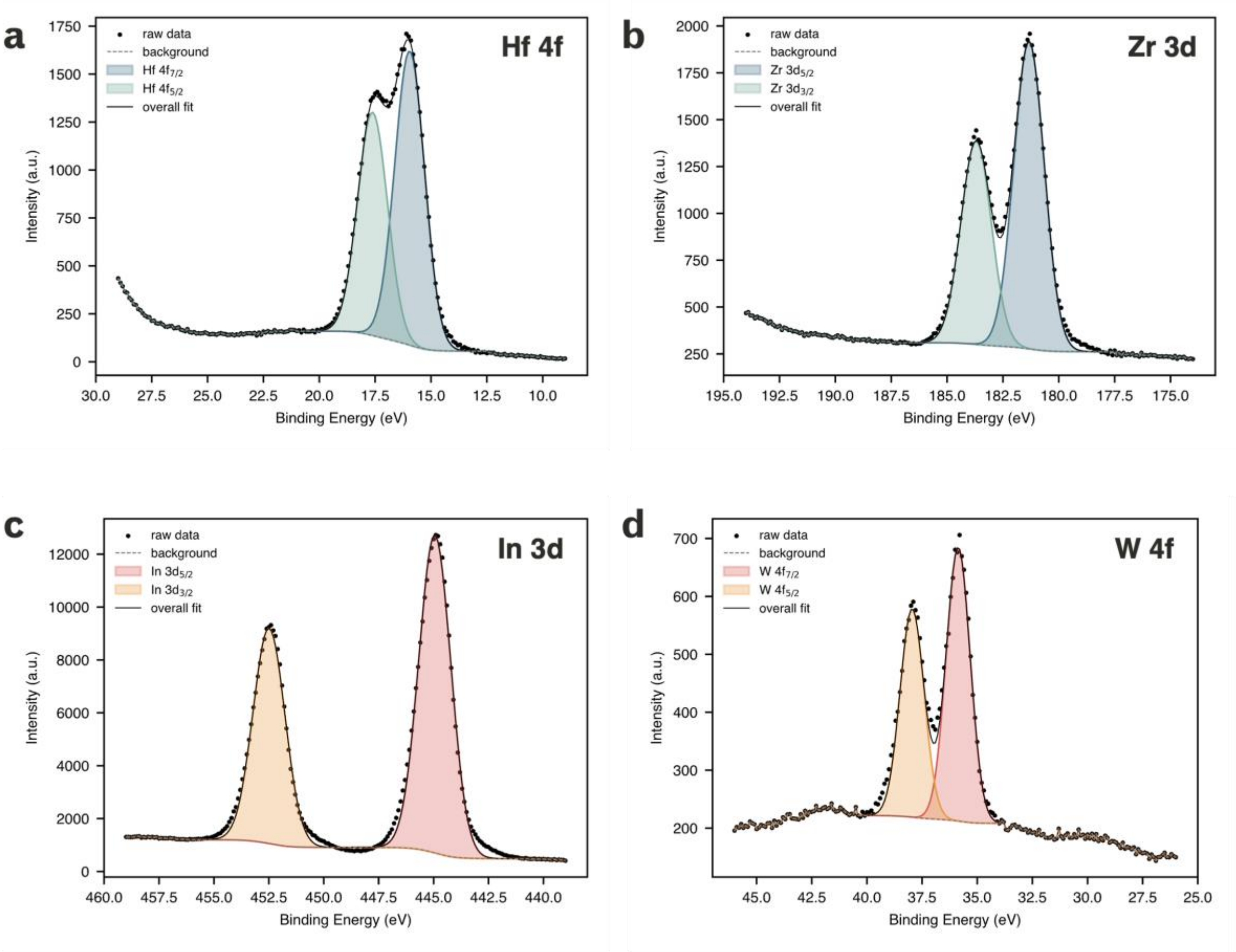

**Supplementary Fig. 1. X-ray photoelectron spectroscopy (XPS) characterization of thin-film stoichiometry and dopant concentration.** a-b, Hf 4f and Zr 3d core-level spectra, respectively, confirming the approximately 1:1 Hf:Zr cation ratio in $Hf_{0.5}Zr_{0.5}O_2$ (HZO). c-d, In 3d and W 4f core-level spectra confirming a nominal W concentration of 2 at% in W-doped $In_2O_3$ (IWO). Spectra were acquired with monochromated Al Kα radiation at a pass energy of 6.5 eV. After background subtraction, each region was fit with spin-orbit doublets with constrained splitting, area ratio, and width. Atomic fractions were calculated from the Hf $4f_{7/2}$, Zr $3d_{5/2}$, W $4f_{7/2}$, and In $3d_{5/2}$ peak areas divided by their relative sensitivity factors, on a cation basis. XPS measurements were routinely performed during fabrication to verify thin-film stoichiometry and dopant incorporation.